\documentclass[11pt]{article}
\usepackage[margin=1in]{geometry}
\usepackage{amsmath,amssymb}
\usepackage[hidelinks]{hyperref}
\newcommand{\ket}[1]{\lvert #1\rangle}
\newcommand{\bra}[1]{\langle #1\rvert}
\title{Quantum analogue integration}
\author{Boaz Tamir\\[3pt]
\small Faculty of Interdisciplinary Studies, Bar-Ilan University, Ramat Gan, Israel\\[2pt]
\small \href{mailto:boaz.tamir@biu.ac.il}{boaz.tamir@biu.ac.il}}
\hypersetup{pdfauthor={Boaz Tamir},pdftitle={Quantum analogue integration}}
\date{}
\begin{document}
\maketitle
\begin{abstract}
A resonantly driven atom accumulates the time integral of a signal in its rotation angle. Can a second atom integrate the signal a second time? We derive the response of two atoms coupled by coherent excitation exchange. In the weak-drive limit the response kernel is sinusoidal. Over times short compared with the exchange time it approaches the linear kernel of a double integrator. Adding a third atom gives a quadratic response kernel at short times and hence a triple integral. A transverse spin measurement recovers the signed output in either case.
\end{abstract}

\section{From Bush's differential analyzer to an atomic spin}
In 1931 Vannevar Bush described the MIT differential analyzer, a mechanical analogue computer for solving ordinary differential equations \cite{bush}. In a wheel-and-disc integrator, the input sets the wheel's distance from the centre of a rotating disc. At constant disc speed, the wheel's angular velocity is proportional to that signed distance. Its accumulated angle therefore represents the time integral of the input. Using the output shaft of one integrator to position the wheel of a second gives, after calibration and with zero initial conditions,
\begin{equation}
 \begin{aligned}
 x(t)&=\int_0^t u(s)\,ds,\\
 y(t)&=\int_0^t x(s)\,ds
      =\int_0^t ds\int_0^s u(v)\,dv
      =\int_0^t(t-s)u(s)\,ds .
 \end{aligned}
\end{equation}
Our aim is to construct a similar analogue double integrator using two atoms. The drive on the first atom supplies the input $u(t)=\Omega(t)$. We seek a measurable spin component of the second atom proportional to $y(t)$ in Eq.~(1).

For the first integration, consider two internal states $\ket0,\ket1$ of one atom. A resonant drive with fixed rotation axis has rotating-frame Hamiltonian $H_1(t)=\hbar\Omega(t)\sigma_y/2$, where $\Omega(t)$ is the signed Rabi frequency. Hamiltonians at different times commute. Starting in $\ket0$, the atom evolves to
\begin{equation}
 \ket{\psi(t)}=\cos\frac{\theta(t)}2\,\ket0+
                 \sin\frac{\theta(t)}2\,\ket1,\qquad
 \theta(t)=\int_0^t\Omega(s)\,ds .
\end{equation}
The angle accumulates the pulse area exactly in this model. The transverse component $\langle\sigma_x\rangle=\sin\theta$ gives a signed linear output for small angles. The population $\sin^2(\theta/2)$ loses the sign, and the final spin state alone cannot count complete turns.

\newpage
\section{How the first atom drives the second}
In a Rydberg blockade experiment, a pair interaction shifts the energy of the doubly excited state through a term $V\ket{rr}\bra{rr}$ \cite{walker}. This changes a neighbouring atom's resonance frequency. A diagonal energy shift alone cannot move an excitation from $\ket{10}$ to $\ket{01}$. For that operation we assume resonant exchange. Such exchange has been observed between selected Rydberg levels \cite{barredo}. Here $\ket0,\ket1$ denote the chosen effective spin states. Applying the model to ground-hyperfine qubits would require implementing exchange in that encoding.

Drive only atom 1 and let the exchange rate $g$ be real and constant. In the resonant rotating frame take
\begin{equation}
 H(t)=\frac{\hbar\Omega(t)}2\,\sigma_y^{(1)}
       +\hbar g\bigl(\ket{01}\bra{10}+\ket{10}\bra{01}\bigr).
\end{equation}
The first digit labels atom 1. For a pair initially in $\ket{00}$ write
\begin{equation}
 \ket{\psi}=c\ket{00}+a\ket{10}+b\ket{01}+d\ket{11},
 \qquad (c,a,b,d)_{t=0}=(1,0,0,0).
\end{equation}
For example, $a=\langle10\vert\psi\rangle$. Projecting the Schr\"odinger equation onto the fixed bra $\bra{10}$ gives
\begin{equation}
 i\hbar\dot a=\bra{10}H\ket\psi
             =i\hbar\,\frac{\Omega}2c+\hbar g b .
\end{equation}
The first term comes from driving $\ket{00}$, since $\sigma_y\ket0=i\ket1$. The second comes from exchanging $\ket{01}$ into $\ket{10}$. The four projections give the exact equations
\begin{align}
 \dot c&=-\tfrac{\Omega}2a, & \dot a&=\tfrac{\Omega}2c-igb,\\
 \dot b&=-iga-\tfrac{\Omega}2d, & \dot d&=\tfrac{\Omega}2b .
\end{align}
Initially the drive builds $a$, while $\dot b(0)=0$. The second atom responds as soon as the first acquires excitation amplitude.

\section{The integration window}
\paragraph{Why keep $c(t)$ close to one?}
The amplitude $c(t)=\langle 00\vert\psi(t)\rangle$ measures the overlap with the initial state. Its squared modulus is the probability of finding both atoms in $\ket0$. Equation~(6) shows that the drive contributes $\Omega(t)c(t)/2$ to $\dot a$. If $c(t)$ varies appreciably, the response to a given input depends on how much the earlier drive has changed $c(t)$. Keeping $c(t)$ close to one makes this term proportional to the applied signal with a fixed gain of $1/2$.

\paragraph{Bounds on the four amplitudes.}
Let $\eta=\int_0^T|\Omega(s)|\,ds$ denote the absolute pulse area. In the ordered basis $(\ket{10},\ket{01})$ of the single-excitation subspace, the exchange Hamiltonian is
\[
 H_{\rm ex}=\hbar g M_{\rm ex},\qquad
 M_{\rm ex}=\begin{pmatrix}0&1\\1&0\end{pmatrix}.
\]
Although $M_{\rm ex}$ has the same entries as $\sigma_x$, it exchanges the two joint states $\ket{10}$ and $\ket{01}$. A local Pauli $X$ operation on either atom would change the excitation number.
Equations~(6) and~(7) give the exact system
\[
 X(t)=\begin{pmatrix}a(t)\\b(t)\end{pmatrix},\qquad
 \dot X(t)=-igM_{\rm ex} X(t)+\frac{\Omega(t)}{2}
 \begin{pmatrix}c(t)\\-d(t)\end{pmatrix}.
\]
The integrating factor $e^{igM_{\rm ex} t}$ gives $\frac{d}{dt}(e^{igM_{\rm ex} t}X)=e^{igM_{\rm ex} t}(\dot X+igM_{\rm ex} X)$. Integrating with $X(0)=0$ gives
\[
 X(t)=\frac12\int_0^t\Omega(s)\,e^{-igM_{\rm ex}(t-s)}
 \begin{pmatrix}c(s)\\-d(s)\end{pmatrix}ds .
\]
Since $M_{\rm ex}$ is Hermitian, the exchange evolution is unitary and preserves the norm of each contribution. By the triangle inequality and normalization of the full state,
\begin{align*}
 \sqrt{|a(t)|^2+|b(t)|^2}
 &=\|X(t)\|\leq\frac12\int_0^t|\Omega(s)|\sqrt{|c(s)|^2+|d(s)|^2}\,ds\\
 &\leq\frac12\int_0^t|\Omega(s)|\,ds\leq\frac{\eta}{2}.
\end{align*}
Each component is bounded by the norm. Thus $|a(t)|\leq\eta/2$ and $|b(t)|\leq\eta/2$ for all $0\leq t\leq T$, without any restriction on $g$.

To bound the other two amplitudes, integrate $\dot c=-\Omega a/2$ and $\dot d=\Omega b/2$ with $c(0)=1$ and $d(0)=0$. This yields
\[
 c(t)-1=-\frac12\int_0^t\Omega(s)a(s)\,ds,\qquad
 d(t)=\frac12\int_0^t\Omega(s)b(s)\,ds .
\]
Substituting the bounds on $a$ and $b$ gives
\begin{align*}
 |c(t)-1|&\leq\frac12\int_0^t|\Omega(s)|\,|a(s)|\,ds
 \leq\frac{\eta}{4}\int_0^t|\Omega(s)|\,ds\leq\frac{\eta^2}{4},\\
 |d(t)|&\leq\frac12\int_0^t|\Omega(s)|\,|b(s)|\,ds
 \leq\frac{\eta}{4}\int_0^t|\Omega(s)|\,ds\leq\frac{\eta^2}{4}.
\end{align*}
Thus, uniformly on $[0,T]$ and independently of $g$,
\[
 a(t)=O(\eta),\qquad b(t)=O(\eta),\qquad
 c(t)=1+O(\eta^2),\qquad d(t)=O(\eta^2).
\]
For a weak drive ($\eta\ll1$), we may therefore set $c=1$ and $d=0$ to first order in the equations for $a$ and $b$. Each omitted correction contains a second-order amplitude change multiplied by the drive, so its time integral is of order $O(\eta^3)$.

\paragraph{Derivation of the linear response.}
In Eqs.~(6) and~(7) the drive contributes $\Omega(t)c(t)/2$ to $\dot a$ and $-\Omega(t)d(t)/2$ to $\dot b$. Using the bounds above, the first-order amplitudes obey
\[
 \dot a_{\rm lin}=\frac{\Omega(t)}2-igb_{\rm lin},
 \qquad \dot b_{\rm lin}=-ig a_{\rm lin}.
\]
Differentiating the second equation and substituting the first gives
\[
 \ddot b_{\rm lin}=-ig\dot a_{\rm lin}
 =-ig\left(\frac{\Omega(t)}2-igb_{\rm lin}\right)
 =-\frac{ig}{2}\Omega(t)-g^2b_{\rm lin}.
\]
Since $a_{\rm lin}(0)=b_{\rm lin}(0)=0$, we also have $\dot b_{\rm lin}(0)=0$.
The resulting differential equation and its solution are
\begin{equation}
 \ddot b_{\rm lin}+g^2b_{\rm lin}=-\frac{ig}{2}\Omega(t),\qquad
 b_{\rm lin}(t)=-\frac{i}{2}\int_0^t\sin[g(t-s)]\,\Omega(s)\,ds .
 \label{eq:kernel}
\end{equation}

\paragraph{Direct verification of Eq.~\eqref{eq:kernel}.}
We verify the integral on the right by differentiating it twice. For a continuous drive, the Leibniz rule gives
\[
 \dot b_{\rm lin}(t)
 =-\frac{i}{2}\sin(0)\,\Omega(t)
 -\frac{ig}{2}\int_0^t\cos[g(t-s)]\,\Omega(s)\,ds .
\]
The term from the upper limit vanishes because $\sin(0)=0$. On differentiating again, the upper limit contributes the driving term because $\cos(0)=1$. Thus
\begin{align*}
 \ddot b_{\rm lin}(t)
 &=-\frac{ig}{2}\cos(0)\,\Omega(t)
 +\frac{ig^2}{2}\int_0^t\sin[g(t-s)]\,\Omega(s)\,ds\\
 &=-\frac{ig}{2}\Omega(t)-g^2b_{\rm lin}(t).
\end{align*}
The last step uses the original integral in Eq.~\eqref{eq:kernel}. Both $b_{\rm lin}(t)$ and $\dot b_{\rm lin}(t)$ vanish at $t=0$ because their integrals have zero length there. The integral therefore satisfies the differential equation and both initial conditions, which determine the solution uniquely.

\paragraph{From linear response to double integration.}
The subscript $\mathrm{lin}$ denotes linearity in the input $\Omega$. For example, doubling the drive doubles $b_{\rm lin}(t)$ at each time. Equation~\eqref{eq:kernel} retains exchange in both directions for any $gT$. When the observation time $T$ is short compared with the exchange timescale $1/|g|$, we have $|g(t-s)|\leq |g|T\ll1$ throughout the integral. Replacing the sine by $g(t-s)$ gives
\begin{equation}
 b_{\rm int}(t)=-\frac{ig}{2}\int_0^t(t-s)\Omega(s)\,ds
 =-\frac{ig}{2}\int_0^t ds\int_0^s\Omega(u)\,du .
 \label{eq:integrator}
\end{equation}
The subscript $\mathrm{int}$ denotes the ideal double-integrator output in amplitude units. Comparing Eq.~\eqref{eq:integrator} with Eq.~(1), we have $b_{\rm int}(t)=(-ig/2)y(t)$ for $u=\Omega$. The weak-drive approximation takes us from the exact amplitude $b$ to $b_{\rm lin}$. The short-time approximation then takes us from $b_{\rm lin}$ to $b_{\rm int}$. The error in this second step follows from $|\sin x-x|\leq |x|^3/6$:
\begin{equation}
 |b_{\rm lin}(t)-b_{\rm int}(t)|
 \leq \frac{|g|^3}{12}\int_0^t(t-s)^3|\Omega(s)|\,ds .
\end{equation}

\newpage
\paragraph{A constant input.}
For $\Omega(t)=\Omega_0$ and $g\ne0$, Eq.~\eqref{eq:kernel} gives
\begin{equation}
 b_{\rm lin}(t)=-\frac{i\Omega_0}{2g}(1-\cos gt)
       =-\frac{ig\Omega_0t^2}{4}
         \left[1-\frac{(gt)^2}{12}+O((gt)^4)\right].
\end{equation}

\paragraph{Comparison with the classical double integrator.}
For the same constant input $u(t)=\Omega_0$, the two classical integrators in Eq.~(1) produce a ramp $x(t)=\Omega_0t$ and a parabola $y(t)=\Omega_0t^2/2$. To see the ramp in the atomic system, differentiate Eq.~(11) and use $\dot b_{\rm lin}=-ig a_{\rm lin}$. This gives $a_{\rm lin}(t)=\Omega_0\sin(gt)/(2g)$. Thus, for $|g|t\ll1$, the calibrated amplitudes satisfy
\[
 2a_{\rm lin}(t)\simeq\Omega_0t=x(t),\qquad
 \frac{2i}{g}b_{\rm lin}(t)\simeq\frac{\Omega_0t^2}{2}=y(t).
\]
The factor $2$ compensates for the $1/2$ in the drive term. The second output also requires division by $-ig$, the factor in the transfer equation. At longer times the atomic response oscillates, whereas the ideal classical outputs continue to grow in magnitude.

\paragraph{Reading the signed result.}
The amplitude $b$ belongs to the pair, but its phase relative to $c$ is accessible locally in the weak-drive regime. For the second atom,
\begin{equation}
 \langle\sigma_y^{(2)}\rangle
 =2\,\mathrm{Im}(c^*b+a^*d)
 \simeq 2\,\mathrm{Im}\,b
 \simeq -g\int_0^t(t-s)\Omega(s)\,ds .
\end{equation}
The first approximation in Eq.~(12) follows from the weak-drive bounds
$a,b=O(\eta)$ and $c-1,d=O(\eta^2)$. Indeed,
\[
 c^*b+a^*d
 =b+\underbrace{(c^*-1)b}_{O(\eta^3)}
   +\underbrace{a^*d}_{O(\eta^3)}
 =b+O(\eta^3).
\]
Thus $\langle\sigma_y^{(2)}\rangle=2\,\mathrm{Im}\,b+O(\eta^3)$ for any exchange time. Only the last step in Eq.~(12) requires $|g|T\ll1$, which allows us to substitute the double integral from Eq.~\eqref{eq:integrator} for $b$.

To see why the measurement basis matters, write $J(t)=\int_0^t(t-s)\Omega(s)\,ds$.
A direct population measurement finds atom 2 in $\ket1$ whenever the pair is in $\ket{01}$ or $\ket{11}$. The probability is therefore $|b|^2+|d|^2$. In the integration regime its leading contribution is $g^2J(t)^2/4$, which loses the sign of $J(t)$.

\newpage
\paragraph{A quarter-turn on the second atom.}
At the end of the integration interval, apply a positive rotation through $\pi/2$ about the $x$ axis of atom 2. A resonant pulse with its phase set along $x$ and area $\int_{\rm pulse}\Omega_{\rm read}(u)\,du=\pi/2$ implements this rotation, assuming negligible exchange during the pulse. Since $\sigma_x^2=I$,
\[
 R_x(\pi/2)=e^{-i\pi\sigma_x/4}
 =\frac{I-i\sigma_x}{\sqrt2}
 =\frac{1}{\sqrt2}\begin{pmatrix}1&-i\\-i&1\end{pmatrix}.
\]
The first atom is left untouched. Applying this matrix to the second digit of each basis state gives
\begin{align*}
 \ket{\psi'}&=(I\otimes R_x(\pi/2))\ket{\psi}\\
 &=\frac{1}{\sqrt2}\bigl[(c-ib)\ket{00}+(a-id)\ket{10}
                  +(b-ic)\ket{01}+(d-ia)\ket{11}\bigr].
\end{align*}

\paragraph{Population readout.}
Let $P_2(0)$ and $P_2(1)$ denote the probabilities of the two outcomes \emph{after} the pulse. Grouping terms by the second digit and summing over atom 1 gives
\begin{align*}
 P_2(0)&=\tfrac12\bigl(|c-ib|^2+|a-id|^2\bigr)
        =\tfrac12+\mathrm{Im}(c^*b+a^*d),\\
 P_2(1)&=\tfrac12\bigl(|b-ic|^2+|d-ia|^2\bigr)
        =\tfrac12-\mathrm{Im}(c^*b+a^*d).
\end{align*}
For example, $|c-ib|^2=|c|^2+|b|^2+2\,\mathrm{Im}(c^*b)$. The same interference term enters $|b-ic|^2$ with the opposite sign. Normalization gives the common term $1/2$ in each probability. Subtraction cancels this term and doubles the interference signal.

\paragraph{Why the population difference measures $\sigma_y$.}
Assigning $+1$ to outcome $0$ and $-1$ to outcome $1$ measures $\sigma_z$ after the pulse. With $R=R_x(\pi/2)$, direct multiplication gives
\[
 R^\dagger\sigma_z R
 =\frac12\begin{pmatrix}1&i\\i&1\end{pmatrix}
 \begin{pmatrix}1&0\\0&-1\end{pmatrix}
 \begin{pmatrix}1&-i\\-i&1\end{pmatrix}
 =\begin{pmatrix}0&-i\\i&0\end{pmatrix}=\sigma_y .
\]
Thus the population difference is exactly the expectation of $\sigma_y$ before the pulse,
\[
 P_2(0)-P_2(1)=\bra{\psi'}I\otimes\sigma_z\ket{\psi'}
 =\bra{\psi}I\otimes\sigma_y\ket{\psi}
 =2\,\mathrm{Im}(c^*b+a^*d).
\]
By Eq.~(12), in the weak-drive and short-time regime this becomes
\[
 P_2(0)-P_2(1)\simeq 2\,\mathrm{Im}\,b
 \simeq 2\,\mathrm{Im}\!\left[-\frac{ig}{2}J(t)\right]=-gJ(t).
\]
For $g\ne0$, repeat the preparation, drive and readout at the same final time. If $N_0$ and $N_1$ count the two outcomes, the estimate of the signed double integral is
\[
 \widehat J(t)=\frac{N_1-N_0}{g(N_0+N_1)}.
\]
This calibrated spin signal plays the role of the second output shaft in Bush's integrator.

\newpage
\section{Three atoms and a triple integral}
Prepare $\ket{000}$ and drive only atom 1 with the same signed Rabi frequency $\Omega(t)$. Assume real, resonant nearest-neighbour exchange rates $g_{12}$ and $g_{23}$. In a Rydberg exchange implementation, $\ket0$ and $\ket1$ can label two selected Rydberg levels, and an excitation denotes a change between these levels. Coherent hopping in a chain of three such atoms has been observed \cite{barredo}. Triple integration is the response predicted here for a weakly driven chain.

\paragraph{Exchange Hamiltonian and equations of motion.}
In the ordered single-excitation basis $(\ket{100},\ket{010},\ket{001})$, the exchange Hamiltonian is
\[
 H_{\rm ex}=\hbar
 \begin{pmatrix}
 0&g_{12}&0\\
 g_{12}&0&g_{23}\\
 0&g_{23}&0
 \end{pmatrix}.
\]
The middle atom exchanges excitation with both neighbours. The two corner zeros express the assumption that atoms 1 and 3 do not exchange excitation directly.

To first order in the drive, the state is
\[
 \ket{\psi(t)}\simeq\ket{000}+a_1(t)\ket{100}+a_2(t)\ket{010}+a_3(t)\ket{001}.
\]
The drive acts on the initial state as
$\hbar\Omega(t)\sigma_y^{(1)}\ket{000}/2=i\hbar\Omega(t)\ket{100}/2$.
Thus, projecting the Schr\"odinger equation onto the three single-excitation states and dividing by $i\hbar$ gives
\[
 \frac{d}{dt}\begin{pmatrix}a_1\\a_2\\a_3\end{pmatrix}
 =-\frac{i}{\hbar}H_{\rm ex}\begin{pmatrix}a_1\\a_2\\a_3\end{pmatrix}
 +\begin{pmatrix}\Omega(t)/2\\0\\0\end{pmatrix}.
\]
Multiplying out the three rows, with $a_j(0)=0$ for all $j$, gives
\begin{align}
 \dot a_1 &= \Omega(t)/2-ig_{12}a_2, \nonumber\\
 \dot a_2 &= -ig_{12}a_1-ig_{23}a_3, \nonumber\\
 \dot a_3 &= -ig_{23}a_2 .\label{eq:chain}
\end{align}

\paragraph{Response of the middle atom.}
Differentiating the second line of Eq.~\eqref{eq:chain} eliminates both neighbouring amplitudes upon substitution of the first and third lines. We find
\begin{align*}
 \ddot a_2&=-ig_{12}\dot a_1-ig_{23}\dot a_3\\
 &=-ig_{12}\left(\frac{\Omega(t)}2-ig_{12}a_2\right)
   -ig_{23}(-ig_{23}a_2)\\
 &=-\frac{ig_{12}}2\Omega(t)-(g_{12}^2+g_{23}^2)a_2 .
\end{align*}
Writing $G=\sqrt{g_{12}^2+g_{23}^2}>0$, we obtain
\[
 \ddot a_2+G^2a_2=-\frac{ig_{12}}2\Omega(t),\qquad a_2(0)=\dot a_2(0)=0 .
\]
As in Eq.~\eqref{eq:kernel}, the oscillator frequency determines the sine kernel. Here both couplings contribute to $G$, while only $g_{12}$ enters the forcing term. Hence
\[
 a_2(t)=-\frac{ig_{12}}{2G}\int_0^t\sin[G(t-s)]\Omega(s)\,ds .
\]

\paragraph{Response of the third atom.}
Integrating the last line of Eq.~\eqref{eq:chain} and substituting the expression for $a_2$ gives
\begin{align*}
 a_3(t)&=-ig_{23}\int_0^t a_2(u)\,du\\
 &=-\frac{g_{12}g_{23}}{2G}\int_0^t du\int_0^u
       \sin[G(u-s)]\Omega(s)\,ds\\
 &=-\frac{g_{12}g_{23}}{2G}\int_0^t\Omega(s)
       \left[\int_s^t\sin[G(u-s)]\,du\right]ds .
\end{align*}
In the last step we reversed the order of integration over $0\leq s\leq u\leq t$.
For each input time $s$, the transfer time $u$ ranges from $s$ to $t$. The inner integral is
\[
 \int_s^t\sin[G(u-s)]\,du
 =\left[-\frac{\cos[G(u-s)]}{G}\right]_{u=s}^{u=t}
 =\frac{1-\cos[G(t-s)]}{G}.
\]
We therefore obtain the full linear response, with exchange in both directions,
\begin{equation}
 a_3(t)=-\frac{g_{12}g_{23}}{2G^2}
 \int_0^t [1-\cos(G(t-s))]\Omega(s)\,ds .
 \label{eq:third}
\end{equation}

\paragraph{From the cosine kernel to triple integration.}
When $GT\ll1$, the expansion
\[
 1-\cos[G(t-s)]=\frac{G^2(t-s)^2}{2}+O\bigl(G^4(t-s)^4\bigr)
\]
holds uniformly for $0\leq s\leq t\leq T$. The leading factor $G^2$ cancels the denominator in Eq.~\eqref{eq:third}. To identify the remaining kernel, define $(If)(t)=\int_0^t f(s)\,ds$. For fixed $s$, the two later integration times satisfy $s\leq v\leq u\leq t$. Thus
\begin{align*}
 (I^3\Omega)(t)
 &=\int_0^t du\int_0^u dv\int_0^v\Omega(s)\,ds\\
 &=\int_0^t\Omega(s)\left[\int_s^t du\int_s^u dv\right]ds\\
 &=\int_0^t\Omega(s)\left[\int_s^t(u-s)\,du\right]ds
 =\frac12\int_0^t(t-s)^2\Omega(s)\,ds .
\end{align*}
Combining the two calculations gives
\begin{equation}
 a_3(t)\simeq-\frac{g_{12}g_{23}}4\int_0^t(t-s)^2\Omega(s)\,ds
 =-\frac{g_{12}g_{23}}2(I^3\Omega)(t).
 \label{eq:triple}
\end{equation}

\newpage
\paragraph{A constant input and the signed output.}
For $\Omega(t)=\Omega_0$, the leading terms at short times show a linear, a quadratic and a cubic response. We obtain
\[
 a_1(t)\simeq\frac{\Omega_0t}{2},\qquad
 a_2(t)\simeq-\frac{ig_{12}\Omega_0t^2}{4},\qquad
 a_3(t)\simeq-\frac{g_{12}g_{23}\Omega_0t^3}{12}.
\]
Each exchange contributes a factor of $-i$, so the third amplitude is real for a real drive. The local spin measurement gives
\[
 \langle\sigma_x^{(3)}\rangle\simeq2\,\mathrm{Re}\,a_3
 \simeq-\frac{g_{12}g_{23}\Omega_0t^3}{6}.
\]
The cubic dependence makes the signal small at early times and limits readout precision.

\paragraph{Direct exchange between the outer atoms.}
Dipolar exchange is long-ranged \cite{barredo}. A real direct coupling $g_{13}$ adds $-ig_{13}a_1$ to $\dot a_3$ and the reciprocal term to $\dot a_1$. The one-hop contribution is $-ig_{13}(I^2\Omega)/2$ at leading order. For a real drive and a calibrated phase reference it appears in $\sigma_y^{(3)}$, while the two-hop contribution appears in $\sigma_x^{(3)}$. Measuring the latter isolates the leading triple integral even with direct exchange. The cosine kernel above assumes $g_{13}=0$; quantitative predictions at longer times require all three measured couplings.

\paragraph{Extension to a nearest-neighbour chain.}
For a chain of $N$ atoms, let $M=H_{\rm ex}/\hbar$ in the single-excitation basis. An input at time $s$ reaches the last atom with transfer amplitude
$[e^{-iM(t-s)}]_{N1}$. Each factor of $M$ moves the excitation by one site. Hence $(M^k)_{N1}=0$ for $k<N-1$, and the only path of length $N-1$ visits the sites in order. The leading term in the exponential is therefore
\[
 [e^{-iM(t-s)}]_{N1}\simeq
 \frac{[-i(t-s)]^{N-1}}{(N-1)!}\prod_{j=1}^{N-1}g_{j,j+1}.
\]
Multiplying by $\Omega(s)/2$ and integrating over $s$ gives the leading short-time response in the weak-drive regime,
\[
 a_N(t)\simeq\frac{(-i)^{N-1}}{2}
 \left(\prod_{j=1}^{N-1}g_{j,j+1}\right)(I^N\Omega)(t),
 \qquad
 (I^N\Omega)(t)=\int_0^t\frac{(t-s)^{N-1}}{(N-1)!}\Omega(s)\,ds .
\]
For a constant input, $(I^N\Omega)(t)=\Omega_0t^N/N!$. This factorial dependence makes the output increasingly difficult to resolve for longer chains at fixed short times and fixed coupling strengths.

\newpage
\section{Discussion}

\paragraph{The two integrators in the Heisenberg picture.}
Which physical quantities play the roles of the two shaft angles in Bush's differential analyzer? For the atomic pair, we can answer this question directly in terms of the transverse spin components. Write $X_j=\sigma_x^{(j)}$, $Y_j=\sigma_y^{(j)}$ and $Z_j=\sigma_z^{(j)}$ for the local Pauli operators on atom $j$. Since $(X_1X_2+Y_1Y_2)/2$ interchanges $\ket{10}$ and $\ket{01}$ and annihilates $\ket{00}$ and $\ket{11}$, Eq.~(3) becomes
\begin{equation}\label{eq:xy}
 H(t)=\frac{\hbar\Omega(t)}{2}Y_1+
      \frac{\hbar g}{2}(X_1X_2+Y_1Y_2).
\end{equation}
The Heisenberg equation $d\langle A\rangle/dt=(i/\hbar)\langle[H,A]\rangle$ gives the exact relations
\begin{equation}\label{eq:heisenberg}\begin{aligned}
 \frac{d}{dt}\langle X_1\rangle
 &=\Omega(t)\langle Z_1\rangle+g\langle Z_1Y_2\rangle,\\
 \frac{d}{dt}\langle Y_2\rangle
 &=-g\langle X_1Z_2\rangle .
\end{aligned}\end{equation}
The second equation shows how the first atom drives the second. The first equation also contains the reciprocal influence of atom 2 on atom 1.

\paragraph{Evaluating $\langle Z_1\rangle$.}
We can evaluate the expectation values in Eq.~\eqref{eq:heisenberg} using the Schr\"odinger-picture state $\ket{\psi(t)}$ of Eq.~(4). The operator $Z_1=\sigma_z\otimes I$ acts on the full two-atom state. Since $\sigma_z\ket0=\ket0$ and $\sigma_z\ket1=-\ket1$, only the terms with first digit $1$ change sign:
\[
 Z_1\ket{\psi(t)}=c\ket{00}-a\ket{10}+b\ket{01}-d\ket{11}.
\]
Taking the inner product with the original state and using normalization gives
\begin{align*}
 \langle Z_1\rangle
 &=\bra{\psi(t)}Z_1\ket{\psi(t)}
 =|c|^2-|a|^2+|b|^2-|d|^2\\
 &=1-2\bigl(|a|^2+|d|^2\bigr).
\end{align*}
Here $|a|^2+|d|^2$ is the probability of finding atom 1 in $\ket1$. Initially this probability is zero, so $\langle Z_1\rangle=1$ exactly. Since $a=O(\eta)$ and $d=O(\eta^2)$ by Section~3, the deviation from one is $O(\eta^2)$. We may therefore replace $\langle Z_1\rangle$ by one to first order in the drive, independently of $gT$.

The two correlations in Eq.~\eqref{eq:heisenberg} simplify in the same way.
\begin{equation}\label{eq:correlations}
 \langle Z_1Y_2\rangle-\langle Y_2\rangle=-4\,\mathrm{Im}(a^*d),
 \qquad
 \langle X_1Z_2\rangle-\langle X_1\rangle=-4\,\mathrm{Re}(b^*d).
\end{equation}
Both differences are $O(\eta^3)$. Thus the reduction to local spin averages follows directly from the weak-drive expansion, without assuming that the atoms remain in a product state.

For $g\ne0$, define the calibrated outputs
\begin{equation}\label{eq:calibrated}
 x(t)=\langle X_1\rangle,\qquad y(t)=-\langle Y_2\rangle/g .
\end{equation}
Substituting $\langle Y_2\rangle=-gy$ into the first-order equations gives
\begin{equation}\label{eq:feedback}
 \dot x=\Omega(t)-g^2y,\qquad \dot y=x,\qquad x(0)=y(0)=0 .
\end{equation}
In Eq.~\eqref{eq:feedback}, the term $-g^2y$ is the feedback due to reverse exchange. Over a short interval, $|g|T\ll1$, its accumulated effect on $x$ is small. To leading order we recover the two stages of Eq.~(1),
\begin{equation}\label{eq:stages}
 x(t)\simeq\int_0^t\Omega(s)\,ds,\qquad
 y(t)\simeq\int_0^t x(u)\,du
 \simeq\int_0^t(t-s)\Omega(s)\,ds .
\end{equation}
Thus the first transverse spin component sets the rate of change of the second calibrated output, just as the first shaft angle sets the angular velocity of the second shaft.

\paragraph{Electric and magnetic coupling.}
In the Rydberg example, electric dipole coupling transfers excitation between two effective spins \cite{barredo}. Magnetic dipole interactions between resonant spins can also supply the transverse exchange term. Magnetic spin exchange has been observed, for example, in an array of erbium atoms \cite{patscheider}. A magnetic implementation of Eq.~(3) would require isolating two levels per atom and accounting for any longitudinal coupling proportional to $Z_1Z_2$. Such a term can shift transition frequencies but cannot by itself transfer population between $\ket{10}$ and $\ket{01}$.

\paragraph{Time ordering and successive integrations.}
A brief input at time $s$ contributes to the second shaft angle for the remaining time $T-s$. In the atomic pair, the same factor comes from the initial growth of the exchange amplitude, $-i\sin[g(T-s)]\simeq-ig(T-s)$. For three atoms, the leading contribution involves two transfers in the order $s\leq t_1\leq t_2\leq T$. Integrating over these times gives $(T-s)^2/2$, the kernel of the triple integral in Eq.~\eqref{eq:triple}.

\paragraph{A test with zero net pulse area.}
A useful experimental test would distinguish successive integrations using the same input. Apply two weak pulses of identical shape and opposite sign, with signed areas $+A$ and $-A$, centred at $s_1<s_2$. Take each centre to be the temporal centroid of its pulse and let both pulses end before $T$. The first integral vanishes, whereas the double integral is
\begin{equation}\label{eq:pulsepair}
 \int_0^T\Omega(s)\,ds=0,\qquad
 J(T)=A(T-s_1)-A(T-s_2)=A(s_2-s_1).
\end{equation}
The first integrator returns to zero, but the second retains a record of the interval between the pulses. Equation~(12) predicts a population difference of approximately $-gA(s_2-s_1)$ after the readout rotation. Reversing the signs of both pulses should reverse this difference. Varying the separation at fixed absolute pulse area tests the predicted time dependence independently of the drive strength.

\paragraph{Accuracy and readout.}
The weak-drive condition controls the linearity of the response. The additional condition $|g|T\ll1$ controls how closely the exchange kernel follows the ideal integration kernel. Reducing $|g|$ at fixed $T$ improves this approximation, but also reduces the measured population difference. To quantify the trade-off, let $D=P_2(0)-P_2(1)$ after the readout pulse. Each outcome, recorded as $+1$ or $-1$, has variance $1-D^2$. For $n$ independent repetitions, the standard deviation of the calibrated estimate is therefore
\begin{equation}\label{eq:precision}
 \operatorname{sd}(\widehat J)=\frac{\sqrt{1-D^2}}{|g|\sqrt n}.
\end{equation}
For small $|D|$, halving $|g|$ requires approximately four times as many repetitions to retain the same statistical precision. Repetition reduces sampling noise but cannot correct a systematic error in the kernel or in the calibration of the readout pulse.

\paragraph{Scope of the model.}
In a longer chain, each additional exchange raises the integration order only when the excitation must pass through all intermediate sites. Direct couplings can introduce lower-order contributions, and loss of coherence limits the usable observation time. A practical demonstration would therefore require independently measured exchange rates and a comparison of the signed output with the classical integral over a range of pulse timings. The model identifies how coherent exchange can implement a prescribed integral over a finite interval. Establishing a computational advantage would also require accounting for input preparation, calibration and repeated readout.

\end{document}